\documentclass[a4paper,11pt]{article}

\usepackage{pos}

\newcommand{\jetscape}{\textsc{Jetscape}}
\newcommand{\matter}{\texttt{MATTER}}
\newcommand{\lbt}{\texttt{LBT}}
\newcommand{\rmrl}{r-\matter+r-\lbt}
\newcommand{\snn}{\sqrt{s_{\mathrm{NN}}}}
\newcommand{\RAA}{R_{\mathrm{AA}}}
\newcommand{\pt}{p_{\mathrm{T}}}
\newcommand{\ptjet}{p_{\mathrm{T}}^{\mathrm{jet}}}

\title{Jet modification in a (3+1)-dimensional medium using the JETSCAPE framework}

\author*[a,b]{Yasuki Tachibana}
\author[c]{Ritoban Datta}
\onbehalf{for the JETSCAPE Collaboration}

\affiliation[a]{Akita International University,\\
Yuwa, Akita-city 010-1292, Japan}
\affiliation[b]{Department of Space Systems Engineering, Kyushu Institute of Technology (Kyutech),\\
Kitakyushu 804-8550, Japan}
\affiliation[c]{Department of Physics and Astronomy, Wayne State University,\\
Detroit, MI 48201, USA}

\emailAdd{tachibana.yasuki935@mail.kyutech.jp}

\abstract{We present an extensive study of jet-related observables within the \jetscape\ framework, employing a fully $(3+1)$-dimensional hydrodynamic medium. Event-by-event simulations are performed at LHC energies, where the longitudinal dynamics and rapidity-dependent medium evolution are incorporated to provide a realistic background for jet propagation. The nuclear modification factors and elliptic anisotropies of jets and charged hadrons, as well as jet substructure observables, are analyzed using a new setup of the multi-stage jet evolution model \rmrl, which incorporates the effects of partonic energy loss in the hadronic phase. Here, jet partons interact with partons inside the hadrons of the thermally excited hadron resonance gas, and the distributions of these partons are effectively described by a temperature-dependent parametrization. Initial-state effects are also included through nuclear parton distribution functions. The model simultaneously describes the suppression of jets, including that at very high transverse momentum, and of charged hadrons in Pb+Pb collisions at $\snn=5.02$~TeV, with the hadronic-phase energy loss providing a significant contribution in peripheral collisions. The elliptic anisotropies are also described within current uncertainties. Finally, we present results for O+O collisions at $\snn=5.36$~TeV obtained with the same parameter set, demonstrating that the model successfully describes the measured charged-hadron suppression.}

\FullConference{\textit{HardProbes2026\\
22-26 June 2026\\
Nashville, Tennessee}}

\begin{document}

\maketitle

\section{Introduction}
\label{intro}
Many jet quenching studies, including our previous works within the \jetscape\ framework~\cite{JETSCAPE:2022jer,JETSCAPE:2023hqn}, have employed boost-invariant $(2+1)$-dimensional medium profiles~\cite{Bjorken:1982qr}, which are a reasonable approximation around midrapidity, where most jet measurements are performed. On the other hand, a $(3+1)$-dimensional medium can be calibrated with observables defined using particles at forward rapidities, such as the flow vectors used to determine the event plane~\cite{JETSCAPE:2026mankolli}. It is also indispensable for future studies of the medium response to jets as three-dimensional objects, the rapidity dependence of jet modification, and jets in asymmetric collision systems~\cite{Tachibana:2020mtb}. As a first step, it is necessary to establish a baseline by confirming that the standard jet observables are consistently described with such a medium. In these proceedings, we present results from \rmrl\ simulations including the nuclear modification of parton distribution functions, on top of a $(3+1)$-dimensional hydrodynamic medium within the \jetscape\ framework~\cite{Putschke:2019yrg}, for Pb+Pb collisions at $\snn=5.02$~TeV and O+O collisions at $\snn=5.36$~TeV.

\section{Model and Simulations}
\label{model}

\subsection{Multi-stage jet evolution with hadronic-phase effects}
\label{multistage}
We perform simulations using \rmrl~\cite{Datta:2025hadronic}, an extension to the hadronic phase of \matter+\lbt, the previous standard setup for the multi-stage in-medium jet evolution model within the \jetscape\ framework~\cite{JETSCAPE:2022jer,JETSCAPE:2017eso}. Here, \matter\ describes the high-virtuality parton shower with reduced medium effects~\cite{Majumder:2013re,Kumar:2025rsa}, and \lbt\ describes the low-virtuality stage based on kinetic theory~\cite{He:2015pra}, including medium response via recoils. In the extension to the hadronic phase, jet partons scatter off the partons inside the hadrons of the thermally excited hadron resonance gas, and the thermal distribution of these partons is modified as
\begin{align}
  f_{\mathrm{mod.}}(E) = \frac{1}{\exp\left[\frac{E}{T}\left(1+\left(\frac{a}{T}\right)^{n}\right)\right] \pm 1}.
  \label{eq:fmod}
\end{align}
At high temperatures, the correction term is negligible, and the usual thermal distribution is recovered. At lower temperatures, it reduces the number of partons in the medium, reflecting that partons are confined in the hadrons of the hadron resonance gas~\cite{Datta:2025hadronic}. With these reduced parton densities, the energy loss calculations can be extended to temperatures well below the transition temperature.

\subsection{Simulation setup}
\label{setup}
\begin{figure}[t]
\centering
\includegraphics[width=0.4\textwidth]{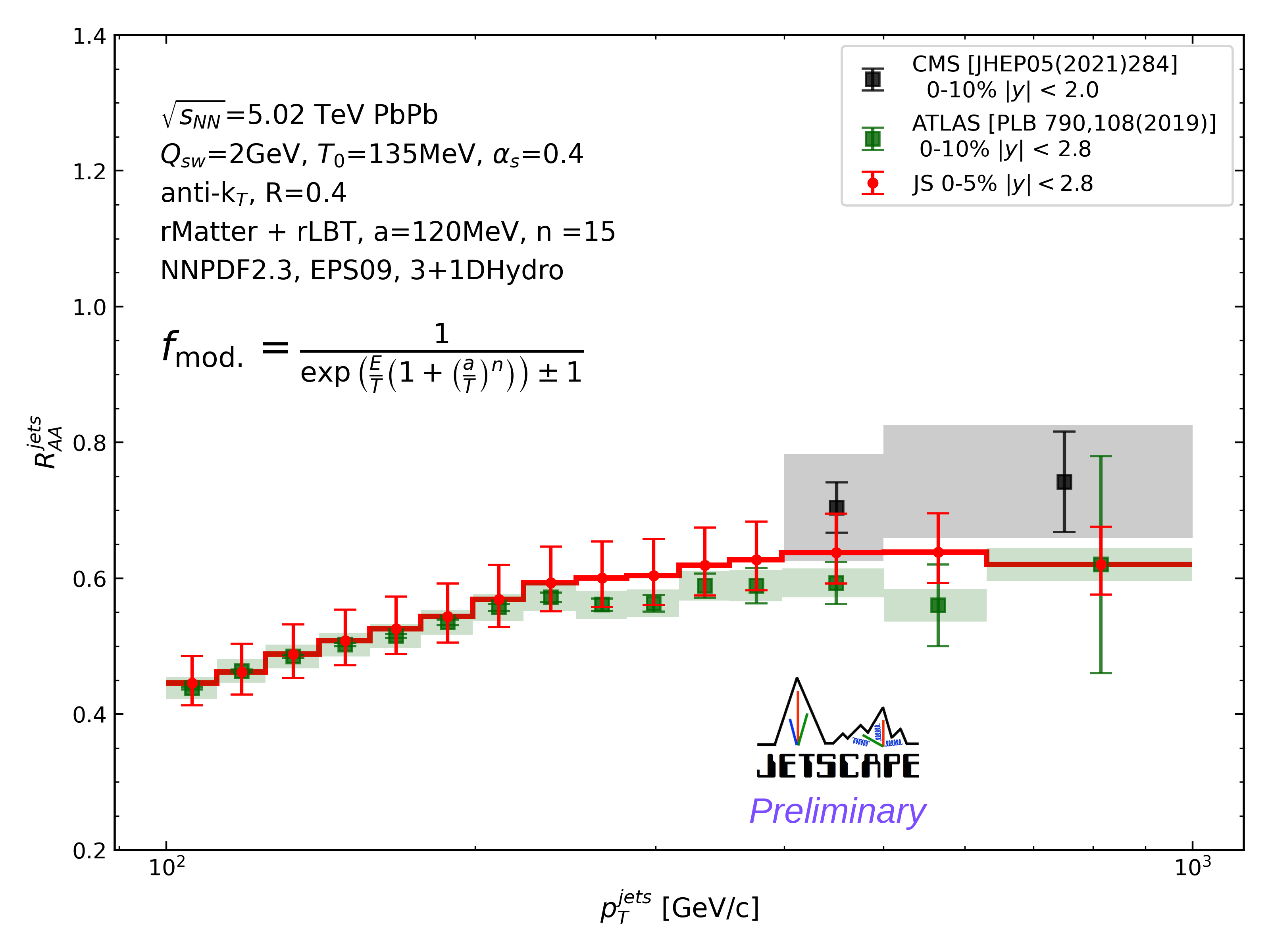}
\includegraphics[width=0.4\textwidth]{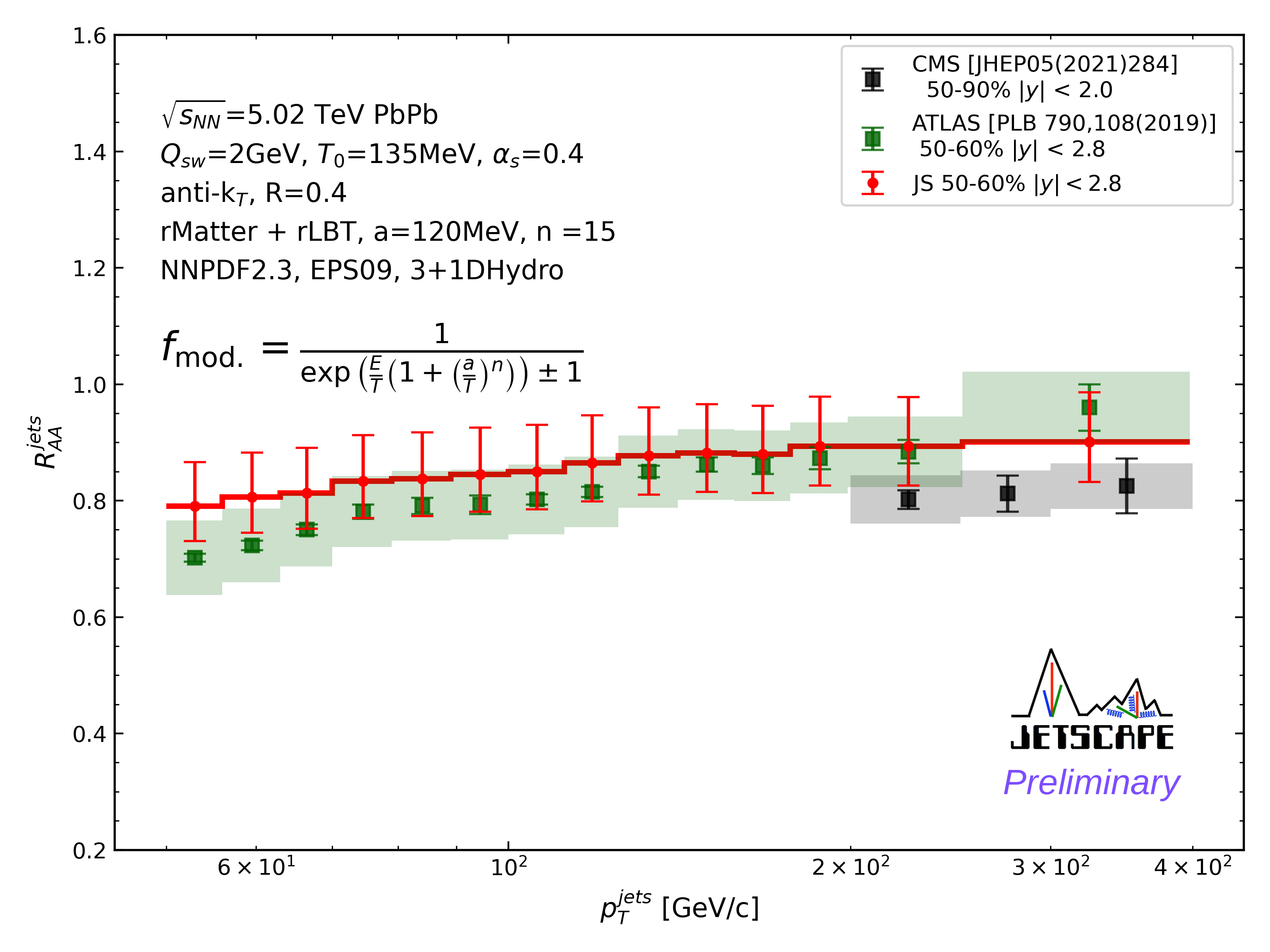}\\
\includegraphics[width=0.4\textwidth]{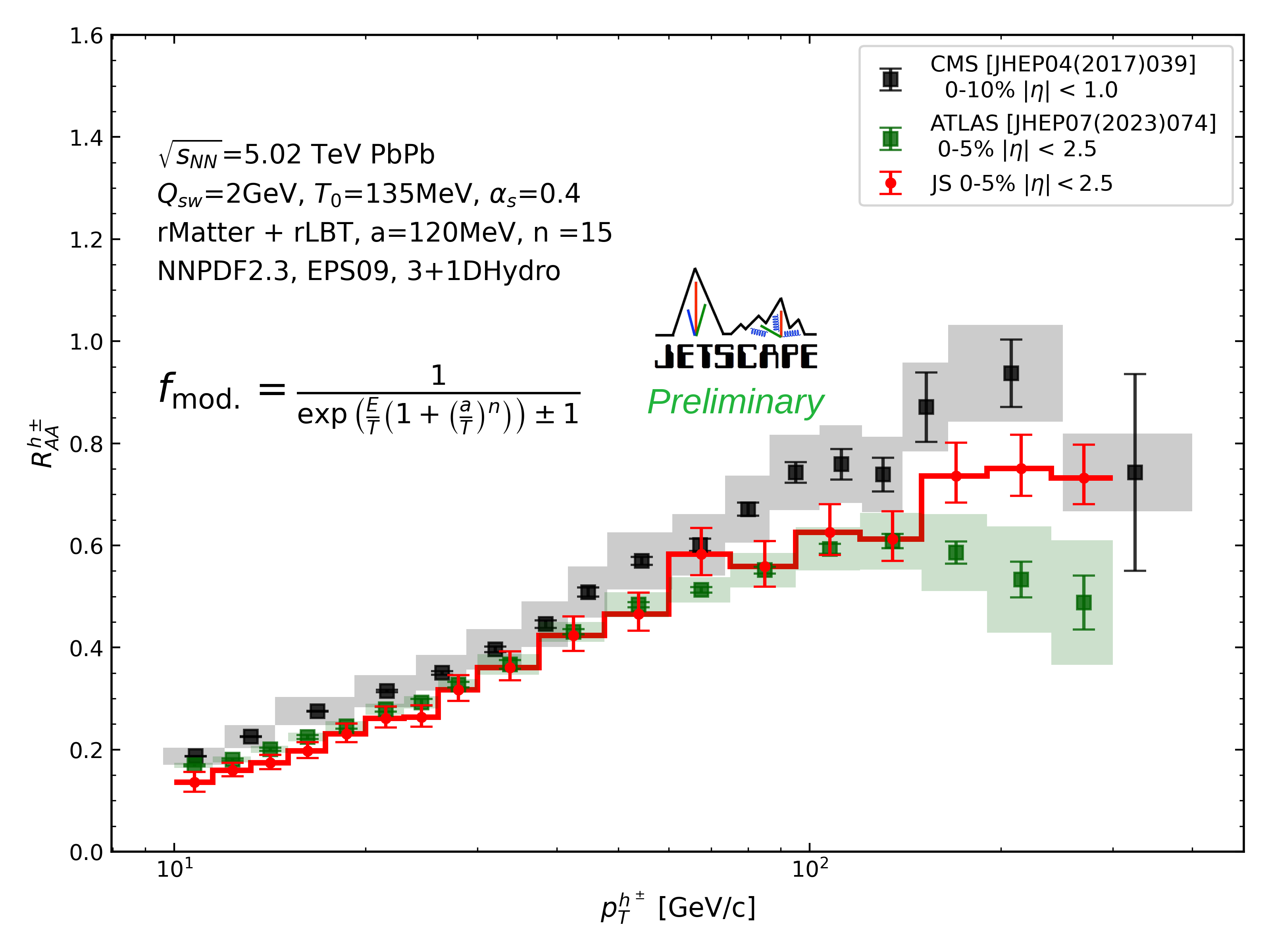}
\includegraphics[width=0.4\textwidth]{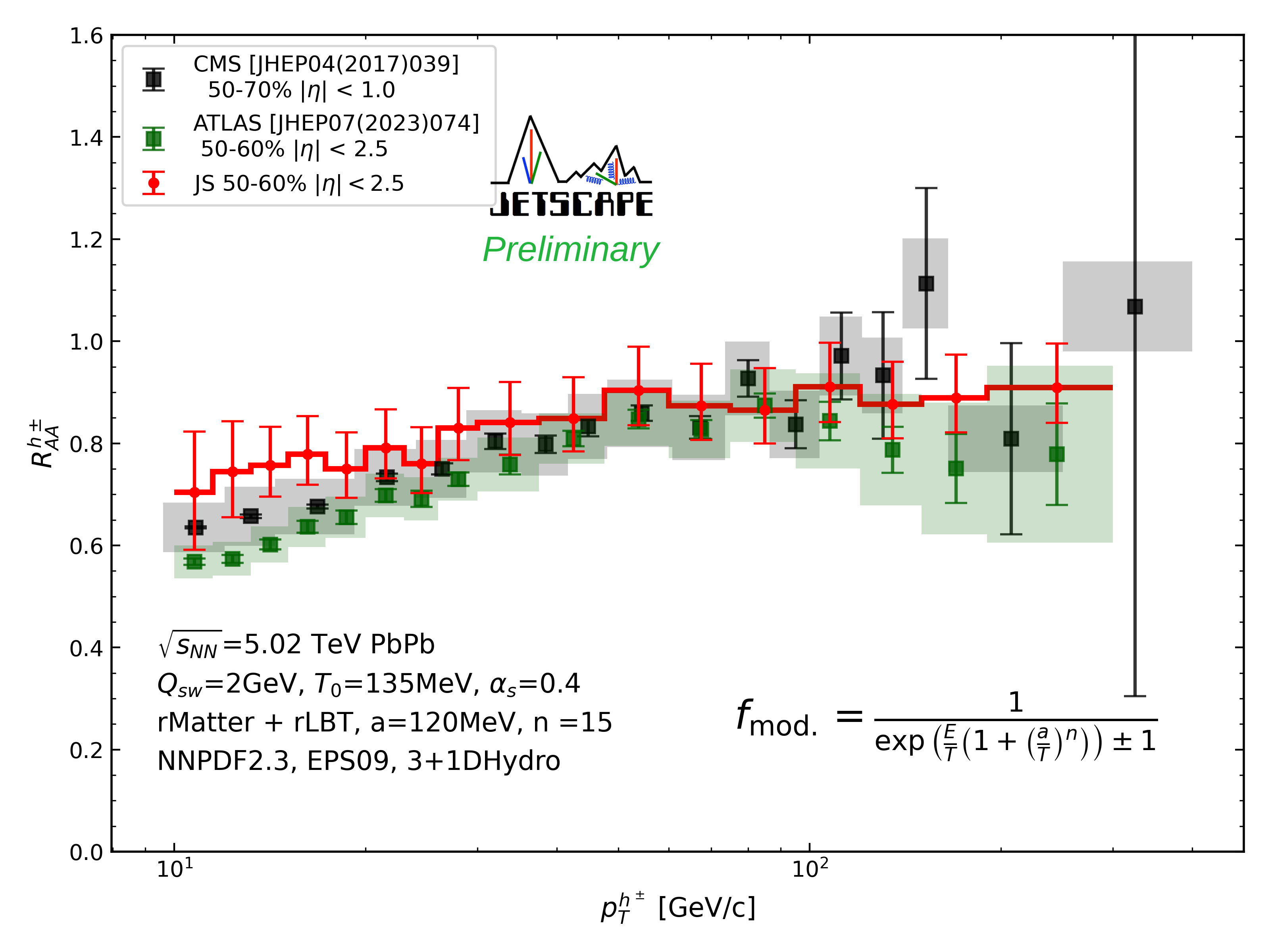}
\caption{Nuclear modification factors $\RAA$ for reconstructed jets with $R=0.4$ (top) and single charged particles (bottom) in 0--5\% (left) and 50--60\% (right) Pb+Pb collisions at $\snn=5.02$~TeV from \mbox{\rmrl}\ in the $(3+1)$-dimensional medium. Experimental data are taken from ATLAS~\cite{ATLAS:2018gwx,ATLAS:2022kqu} and CMS~\cite{CMS:2021vui,CMS:2016xef}.}
\label{fig-raa}
\end{figure}

For the bulk medium, we employ the 3D Monte Carlo Glauber model~\cite{Shen:2017bsr,Shen:2022oyg} for the initial condition and the $(3+1)$-dimensional viscous hydrodynamics \textsc{music}~\cite{Schenke:2010nt,Denicol:2018wdp} for the subsequent space-time evolution. The hard scatterings are generated by \textsc{pythia}~8~\cite{Sjostrand:2019zhc} with initial-state radiation and multi-parton interactions. For p+p collisions, we employ the NNPDF2.3 parton distribution functions~\cite{Ball:2012cx} and the \jetscape\ PP19 tune~\cite{JETSCAPE:2019udz}, with the vacuum shower simulated by \matter. For nucleus-nucleus collisions, we include the nuclear modification of the parton distribution functions using EPS09~\cite{Eskola:2009uj} for Pb+Pb and EPPS21~\cite{Eskola:2021nhw} for O+O collisions. For the in-medium shower by \rmrl, we set the switching virtuality between the two modules to $Q_{\mathrm{sw}}=2$~GeV and $\alpha_{\mathrm{s}}=0.4$, together with $a=120$~MeV and $n=15$ in Eq.~(\ref{eq:fmod}), and apply the jet-medium interaction down to $T_{0}=135$~MeV. Finally, all partons are hadronized via the Lund string model in \textsc{pythia}~8.

\section{Results}
\label{results}

\subsection{Nuclear modification factors in Pb+Pb collisions}
\label{raa}
\begin{figure}[t]
\centering
\includegraphics[width=0.4\textwidth]{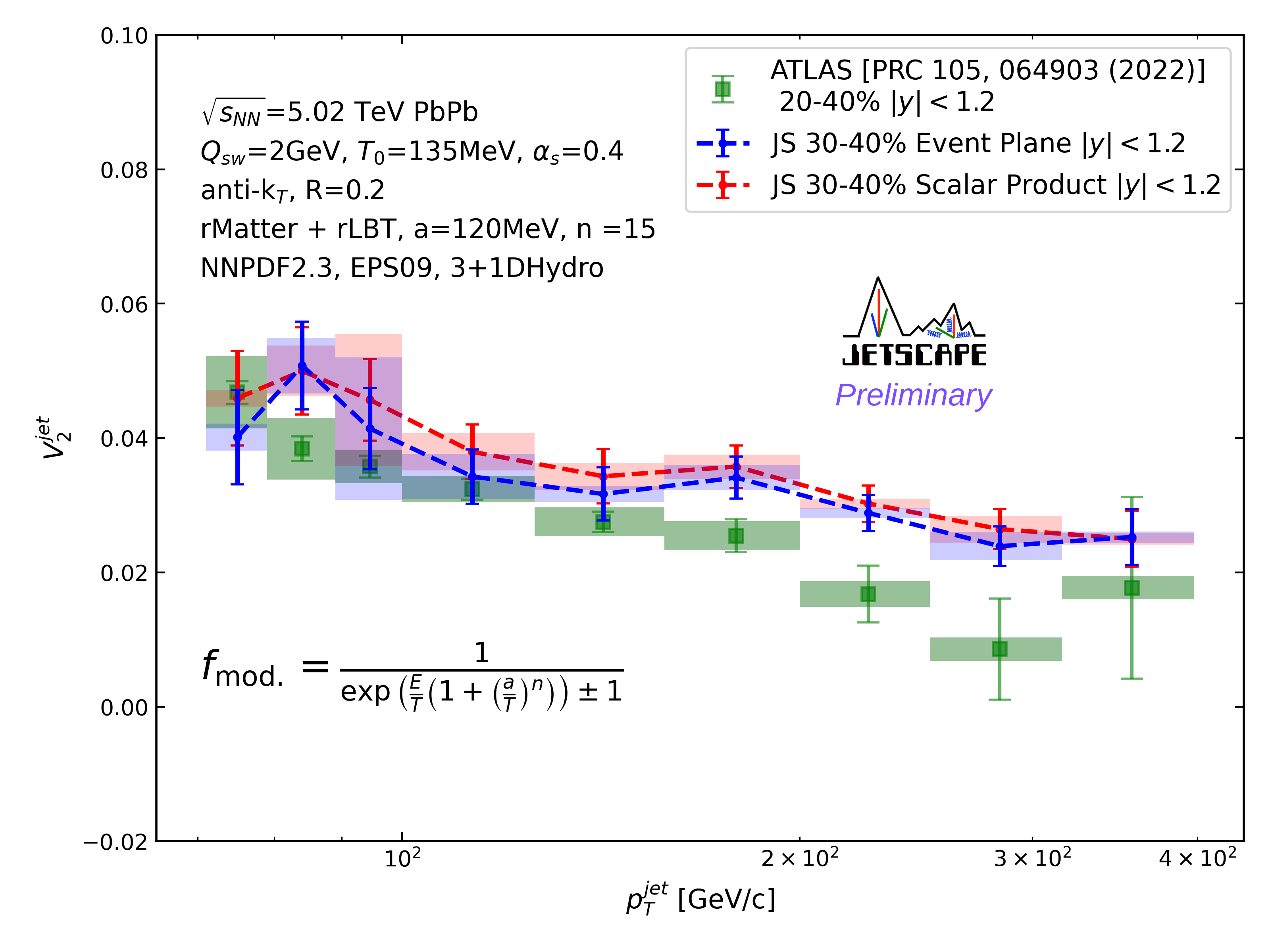}
\includegraphics[width=0.4\textwidth]{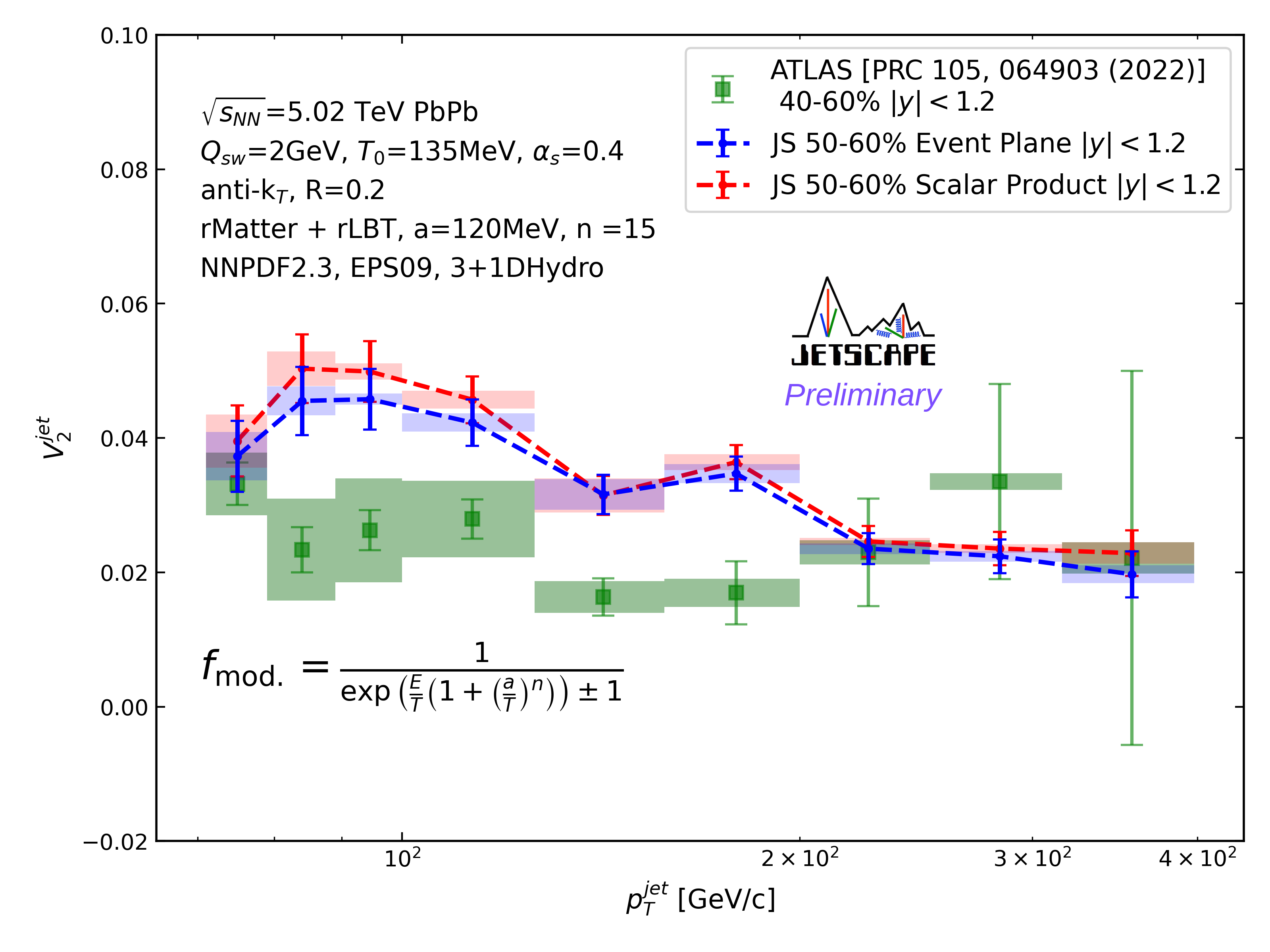}\\
\includegraphics[width=0.4\textwidth]{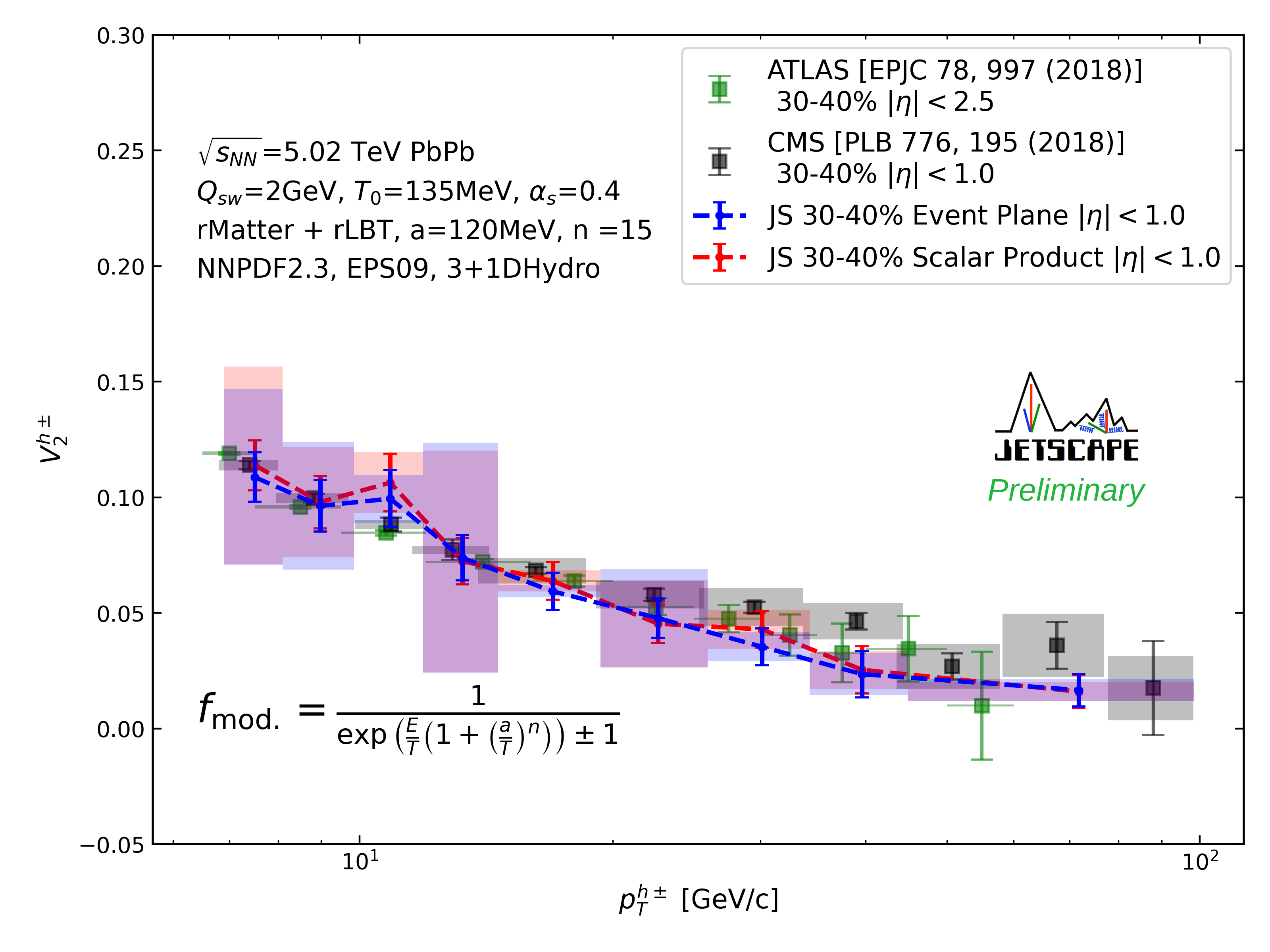}
\includegraphics[width=0.4\textwidth]{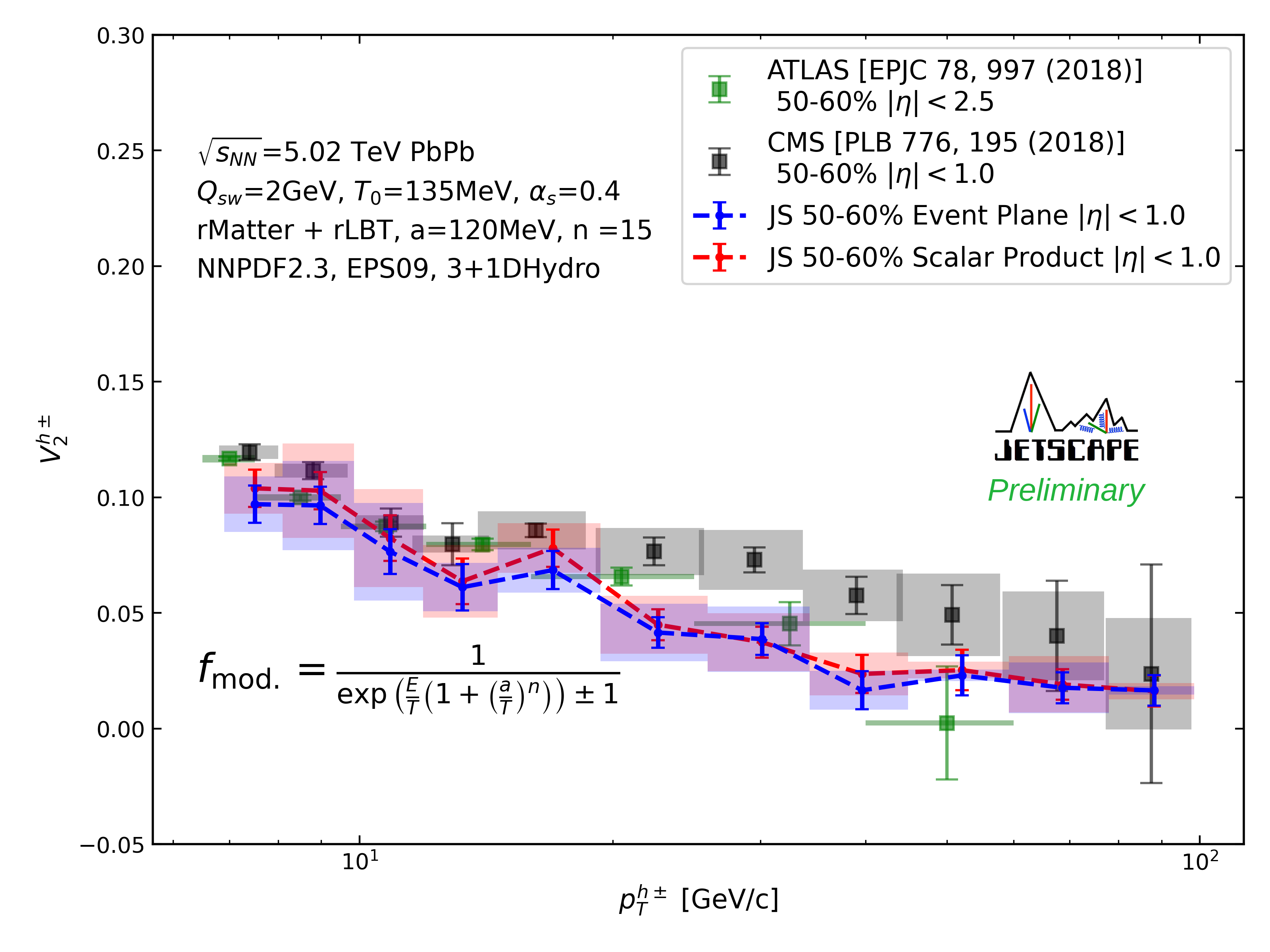}
\caption{Elliptic anisotropy coefficients $v_{2}$ of reconstructed jets with $R=0.2$ (top) and single charged particles (bottom) in 30--40\% (left) and 50--60\% (right) Pb+Pb collisions at $\snn=5.02$~TeV. The results obtained with the event-plane (blue) and scalar-product (red) methods are shown. Experimental data are taken from ATLAS~\cite{ATLAS:2021ktw,ATLAS:2018ezv} and CMS~\cite{CMS:2017xgk}.}
\label{fig-v2}
\end{figure}

Figure~\ref{fig-raa} shows $\RAA$ in Pb+Pb collisions. In the most central (0--5\%) collisions (left panels), the model simultaneously describes the suppression of jets and single charged particles over a wide range of transverse momentum. In our previous study with a $(2+1)$-dimensional medium and without the nuclear modification of the parton distribution functions~\cite{JETSCAPE:2022jer}, the jet $\RAA$ continued to rise toward high $\ptjet$ and overshot the ATLAS data at $\ptjet \gtrsim 500$~GeV. With the nuclear PDF effects included, the model captures the significant suppression at very high $\ptjet$ while maintaining the description of the charged-particle $\RAA$. In peripheral (50--60\%) collisions (right panels), the data are also reproduced, with a significant contribution from the energy loss in the hadronic phase~\cite{Datta:2025hadronic}.

\subsection{Elliptic anisotropy in Pb+Pb collisions}
\label{v2}
Figure~\ref{fig-v2} shows $v_{2}$ of jets and charged particles obtained with two analysis methods, the event-plane and scalar-product methods, which are largely consistent with each other. The inclusion of the nuclear PDF effects reduces the yield of high-$\pt$ hard processes and thus requires a stronger coupling to reproduce the $\RAA$ data ($\alpha_{\mathrm{s}}=0.4$, compared to $\alpha_{\mathrm{s}}=0.3$ in Ref.~\cite{JETSCAPE:2022jer}). The stronger jet-medium coupling in turn enhances the azimuthal anisotropy. As a result, the model describes the $v_{2}$ of both jets and charged particles in reasonable agreement with the data within the current uncertainties.

\subsection{Charged-particle suppression in O+O collisions}
\label{oo}
\begin{figure}[t]
\centering
\includegraphics[width=0.45\textwidth]{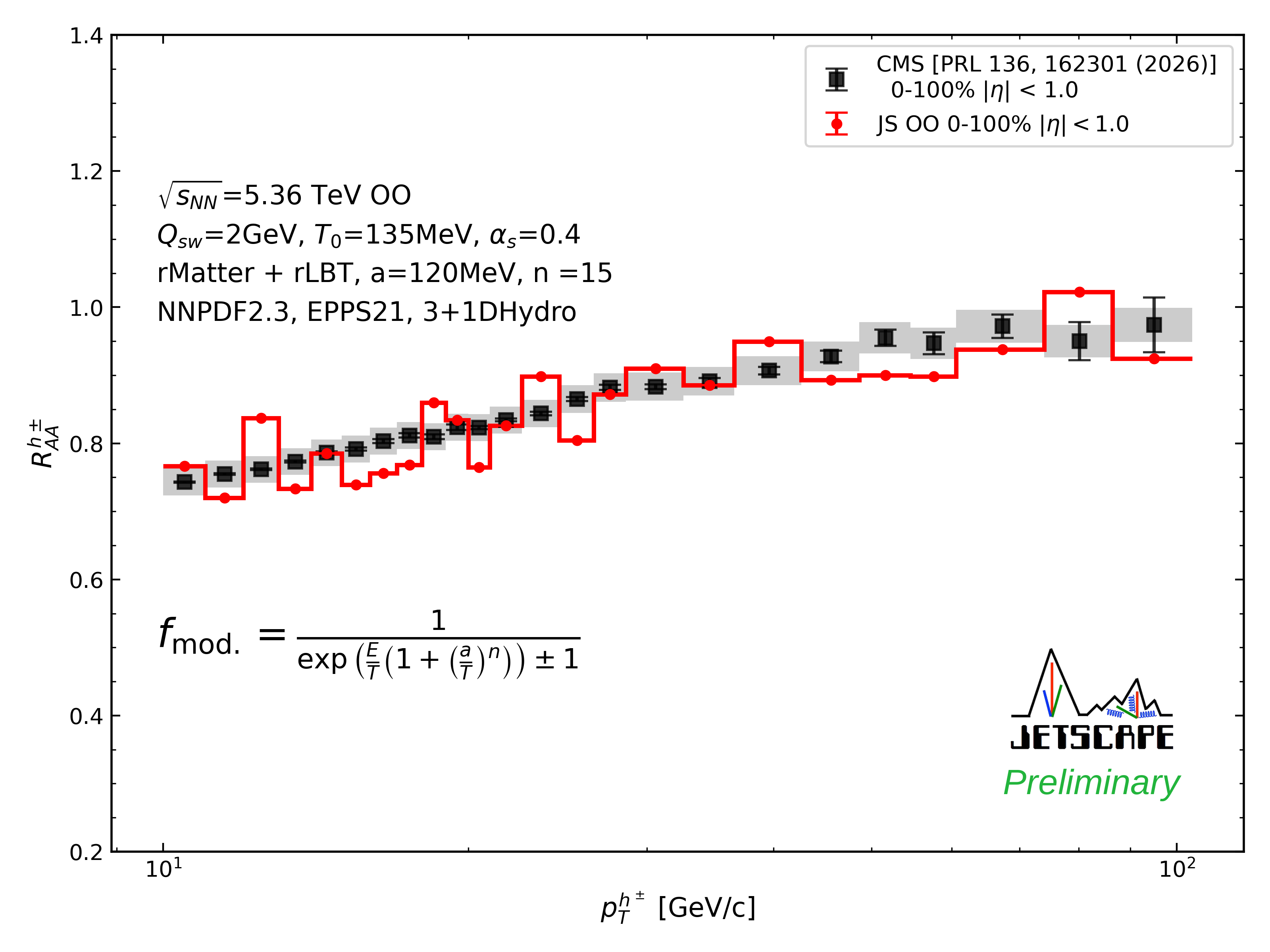}
\caption{Nuclear modification factor $\RAA$ for single charged particles in minimum-bias (0--100\%) O+O collisions at $\snn=5.36$~TeV, obtained with the same jet-medium interaction parameters as for Pb+Pb collisions. Experimental data are taken from CMS~\cite{CMS:2025OO}.}
\label{fig-oo}
\end{figure}

\begin{figure}[t]
\centering
\includegraphics[width=0.68\textwidth]{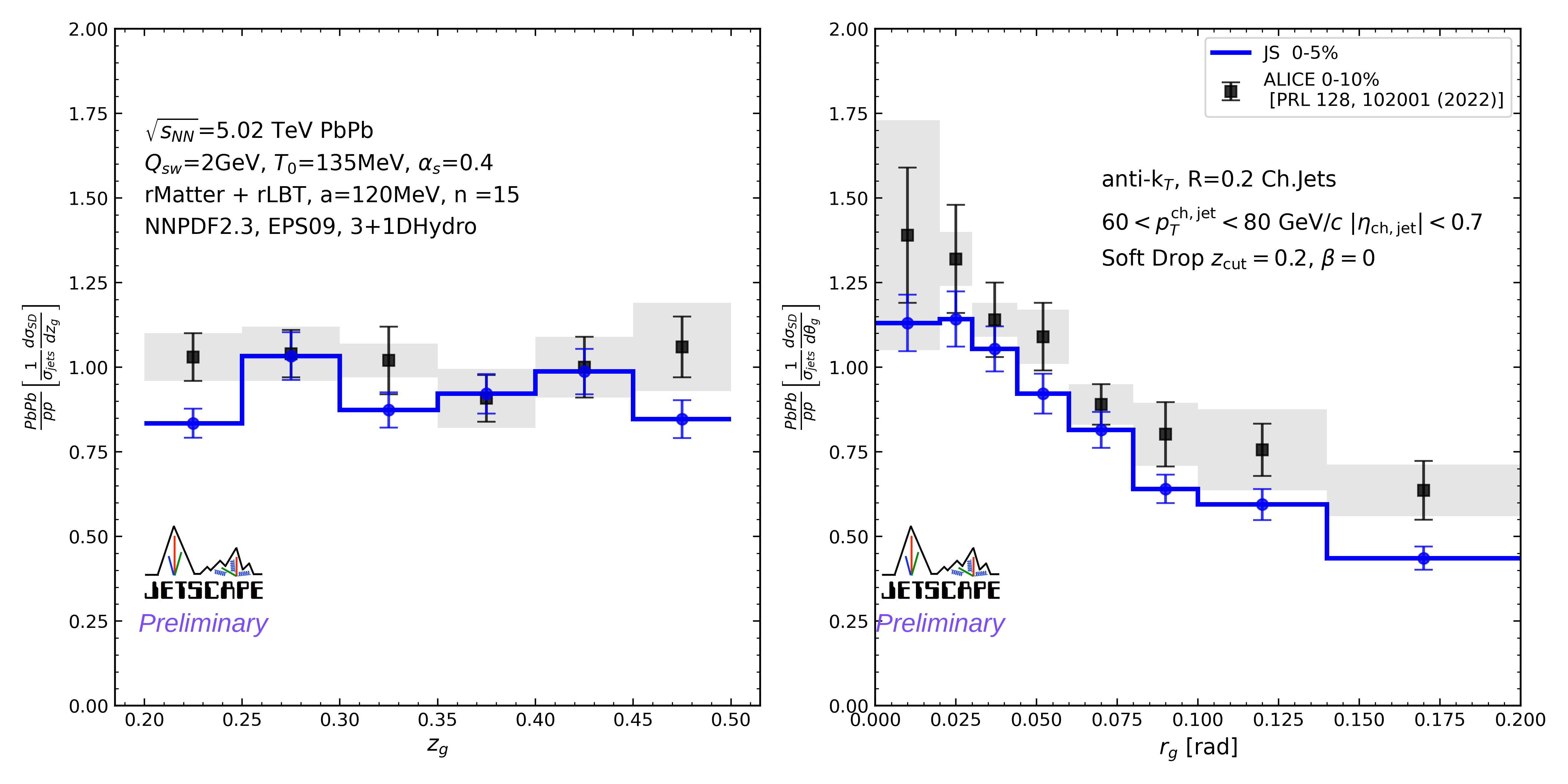}
\caption{Pb+Pb/p+p ratios of the Soft Drop groomed momentum sharing fraction $z_{\mathrm{g}}$ (left) and groomed splitting radius $r_{\mathrm{g}}$ (right) distributions for charged jets with $R=0.2$ and $60<\pt^{\mathrm{ch,jet}}<80$~GeV/$c$ in 0--5\% Pb+Pb collisions at $\snn=5.02$~TeV, with $z_{\mathrm{cut}}=0.2$ and $\beta=0$. Experimental data for 0--10\% centrality are~taken from ALICE~\cite{ALargeIonColliderExperiment:2021mqf}.}
\label{fig-sd}
\end{figure}

The recent CMS measurement has established a clear suppression of charged particles in O+O collisions~\cite{CMS:2025OO}. Figure~\ref{fig-oo} presents our result for minimum-bias O+O collisions. Without any retuning of the jet-medium interaction parameters obtained for Pb+Pb collisions, the model describes the magnitude and the $\pt$ dependence of the measured suppression well.

\subsection{Jet substructure in Pb+Pb collisions}
\label{substructure}
Finally, Fig.~\ref{fig-sd} shows the modification of Soft Drop groomed jet substructure observables~\cite{Larkoski:2014wba}. The $z_{\mathrm{g}}$ distribution shows almost no modification, consistent with the ALICE data, while the $r_{\mathrm{g}}$ distribution is suppressed toward large $r_{\mathrm{g}}$, following the trend of the data. As we demonstrated in our previous studies, this apparent narrowing largely arises due to the selection bias, since jets with wider hard splittings lose more energy and are less likely to pass the $\ptjet$ trigger condition~\cite{JETSCAPE:2023hqn,JETSCAPE:2025rip}.

\section{Summary}
\label{summary}
We have presented jet modification studies in a $(3+1)$-dimensional hydrodynamic medium using the multi-stage \rmrl\ model within the \jetscape\ framework, which includes the partonic energy loss in the hadronic phase. With the nuclear PDF effects included, the model provides an improved description of the jet suppression at very high $\ptjet$ in Pb+Pb collisions, while simultaneously describing the charged-particle suppression. The energy loss in the hadronic phase is especially effective in peripheral collisions. The elliptic anisotropies are also described within the~current uncertainties. Moreover, the model reproduces the sizable charged-particle suppression in O+O collisions with the same parameter set as for Pb+Pb collisions. These results lay the foundation for further $(3+1)$-dimensional jet studies, such as rapidity-dependent jet modification and jets in asymmetric collision systems.

\acknowledgments
This work was supported in part by the National Science Foundation (NSF) within the framework of the JETSCAPE collaboration, under grant numbers OAC-2004571 (CSSI:X-SCAPE) and OAC-2514008 (CSSI:C-SCAPE). R.D. was supported in part by the U.S. Department of Energy (DOE) under grant number DE-SC0013460 and by the NSF under grant number OAC-2004571. Y.T. was supported in part by JSPS KAKENHI Grant Number 25K07303.

\end{document}